\documentclass[aps,prl,twocolumn,superscriptaddress,nofootinbib,floatfix,preprintnumbers]{revtex4-2}
\usepackage{amsmath,amssymb,graphicx,xcolor}
\usepackage[colorlinks,allcolors=blue!50!black]{hyperref}

\newcommand{\T}{\mathbf{T}}
\newcommand{\D}{\mathbf{D}}
\newcommand{\Q}{\mathbf{Q}}
\newcommand{\X}{\mathbf{X}}
\newcommand{\sect}[1]{\vspace{\baselineskip}\paragraph*{#1}}

\begin{document}

\preprint{MPP-2026-248}
\title{Three-loop soft anomalous dimension of three Maldacena--Wilson lines\\ in $\mathcal{N}=4$ super Yang--Mills theory}

\author{Johannes M. Henn}
\email{henn@mpp.mpg.de}
\affiliation{Max-Planck-Institut f\"ur Physik (Werner-Heisenberg-Institut),
Boltzmannstra\ss e 8, 85748 Garching, Germany}

\date{\today}

\begin{abstract}
We compute the three-loop soft anomalous dimension of three timelike
Maldacena--Wilson lines in $\mathcal{N}=4$ super Yang--Mills theory, for
generic cusp angles and scalar couplings. Individual webs have a K3 leading
singularity. We show that it cancels between the webs with two three-point
vertices and those with a four-point vertex. The result is simple: a cubic polynomial
in three generalized cusp variables, whose coefficients are polylogarithms
of uniform weight five with ten symbol letters. We obtain the full analytic formula by combining
high-precision numerics with a bootstrap.
\end{abstract}

\maketitle

\sect{Introduction.}
\begin{figure*}
  \centering
  \includegraphics[width=0.92\textwidth]{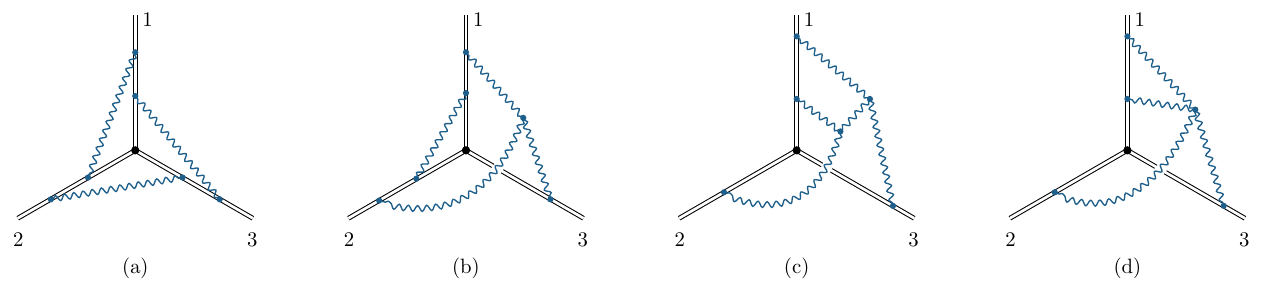}
  \caption{Examples of three-loop webs connecting three Maldacena--Wilson
  lines (thick lines): (a) one exchange between each pair of lines, (b) a
  three-point vertex with an exchange, (c) the H-shaped web with two
  three-point vertices, (d) the web with a four-point vertex, with the same
  endpoints as (c). The maximal cuts of (c) and (d) have a K3 leading
  singularity, which cancels in their sum, Eq.~\eqref{eq:V4pinch}. Wavy
  lines stand for gluons and scalars; a wavy line drawn across a Wilson line
  does not attach to it.}
  \label{fig:webs}
\end{figure*}
The cusp anomalous dimension of two Maldacena--Wilson
lines~\cite{Maldacena:1998im,Rey:1998ik} is one of the most studied
observables of $\mathcal{N}=4$ super Yang--Mills theory. It depends on the
angle between the lines and on the angle between their couplings to the
scalars, is known to high loop order~\cite{Correa:2012nk,Henn:2013wfa}, and
in the planar limit is determined at any coupling by
integrability~\cite{Correa:2012hh,Drukker:2012de,Gromov:2012eu}. Much less is
known for several lines. Already for three lines the anomalous dimension
depends on three cusp angles and three scalar angles, and new correlations in
color space appear.

The same correlations govern the infrared divergences of scattering
amplitudes with massless~\cite{Korchemsky:1987wg,Aybat:2006mz,Becher:2009cu,Gardi:2009qi,Dixon:2008gr}
and massive~\cite{Becher:2009kw} colored particles,
which enter the resummation of soft-gluon emission, for example in top-quark
pair production~\cite{Beneke:2009rj,Czakon:2009zw,Ahrens:2010zv,Czakon:2018nun}.
In QCD the soft anomalous dimension is known through three loops for massless
particles~\cite{Almelid:2015jia,Almelid:2017qju} and for one massive
particle~\cite{Liu:2022elt,Gardi:2025lws}; three massive lines are correlated
already at two loops~\cite{Mitov:2009sv,Ferroglia:2009ep,Ferroglia:2009ii},
see Ref.~\cite{Gardi:2025ule} for two massive and one massless line.
The massive cusp is known at three loops~\cite{Grozin:2014hna,Grozin:2015kna}
and at four loops in expansions in the
angle~\cite{Grozin:2017css,Bruser:2019auj,Grozin:2022wse}, see also
Ref.~\cite{Kidonakis:2026zfj}.
Beyond the cusp, no three-loop result with two or more massive lines is
available~\cite{Gardi:2026zxs,Gardi:2025auw}; one three-loop diagram was
computed in Ref.~\cite{Henn:2023pqn}, and a method for the H-shaped graphs
with two massive and one lightlike line was outlined in
Ref.~\cite{He:2026syr}.

In this Letter we compute the three-loop soft anomalous dimension of three
Maldacena--Wilson lines, at generic angles and scalar couplings. The coupling
to the scalars, suggested for three-line webs in Ref.~\cite{Henn:2023pqn},
has three consequences. First, the result is a polynomial in three variables
$\xi_{ij}$ that combine the cusp angles with the scalar
couplings~\cite{Henn:2013wfa}. Second, individual webs have a leading singularity
that is the holomorphic two-form of a K3 surface, but it cancels between
webs, by the same mechanism that removes exchanges with both ends on one
line. Third, the
result is simple: it lies in a space of polylogarithms of uniform weight
five. We evaluate all three-loop integrals numerically to high
precision with the new code UNICA~\cite{debb:toappear} and obtain the full analytic functions by a
bootstrap: an ansatz of iterated integrals whose coefficients are fixed by
the numerical data.

\sect{Setup.}
Line $i$ has velocity $v_i$, $v_i^2=1$, and scalar coupling $n_i$, a unit
vector in $\mathbb{R}^6$. For each pair of lines we define the cusp angle
$\phi_{ij}$ and the variable $\xi_{ij}$ by
\begin{equation}
  \cosh \phi_{ij} = -v_i\cdot v_j , \qquad
  \xi_{ij} = \frac{\cosh \phi_{ij} + n_i\cdot n_j}{\sinh \phi_{ij}} .
  \label{eq:vars}
\end{equation}
The functions below are real for $\phi_{ij}>0$; physical configurations
follow by analytic continuation. We expand $\Gamma=\sum_L a^L\Gamma^{(L)}$ in
$a=g^2/(16\pi^2)$, in dimensional reduction~\cite{Siegel:1979wq} with minimal
subtraction. Following the notation of Ref.~\cite{Gardi:2026zxs}, the soft
anomalous dimension of three lines is
\begin{align}
  \Gamma^{(1)} ={}& \sum_{i<j} \D_{(ij)}\,\gamma^{(1)}_{ij} ,
  \label{eq:G1}\\
  \Gamma^{(2)} ={}& \sum_{i<j} \D_{(ij)}\,\gamma^{(2)}_{ij}
    + \T_{(123)}\, F^{(2)} ,
  \label{eq:G2}
\end{align}
\begin{equation}
  \begin{split}
  \Gamma^{(3)} ={}& \sum_{i<j} \D_{(ij)}\,\gamma^{(3)}_{ij}
    + \sum_{i<j} \X_{(ij)}\, h^{(3)}(\phi_{ij}) \\
  &+ C_A\, \T_{(123)}\, F^{(3)}
    + \sum_{\substack{i,\;j<k\\ j,k\neq i}} \Q_{(ij;ik)}\, K^{(3)}_i .
  \end{split}
  \label{eq:colour}
\end{equation}
Here
\begin{equation}
  \D_{(ij)} = \T_i\cdot\T_j , \qquad
  \T_{(123)} = \mathrm{i}f_{abc}\,\T_1^a\T_2^b\T_3^c ,
  \label{eq:DT}
\end{equation}
and
\begin{equation}
  \begin{split}
  \Q_{(ij;ik)} &= \tfrac12 f_{abe}f_{cde}\{\T_i^a,\T_i^c\}\,\T_j^b\,\T_k^d ,\\
  \X_{(ij)} &= \tfrac14 f_{abe}f_{cde}\{\T_i^a,\T_i^c\}\{\T_j^b,\T_j^d\}
     + \tfrac18 C_A^2\, \D_{(ij)} .
  \end{split}
  \label{eq:QX}
\end{equation}
The line indices $i,j,k$ run from 1 to~3. The dipole terms are known (see
below); the three-loop functions $F$, $h$ and $K_i$, where we drop the
superscript~$(3)$ from now on, are the new results of this Letter. We have
not used color conservation. There are no terms
proportional to the Casimirs, because a straight Maldacena--Wilson line is
supersymmetric.

The dipole terms $\gamma^{(L)}_{ij}$ are the cusp anomalous dimension,
known through three loops~\cite{Correa:2012nk,Henn:2013wfa}. Through two loops,
\begin{equation}
  \begin{split}
  \gamma^{(1)}_{ij} &= -4\,\xi\,\phi ,\\
  \gamma^{(2)}_{ij} &= \tfrac83\,C_A\,\xi\,\phi\,(\phi^2+\pi^2)\\
  &\quad - 4\,C_A\,\xi^2\big[G_{0,1,0}(x^2) + \tfrac23\phi^3
     + \tfrac{\pi^2}{3}\phi - 2\zeta_3\big] ,
  \end{split}
  \label{eq:cusp}
\end{equation}
with $\xi=\xi_{ij}$, $\phi=\phi_{ij}$ and $x=x_{ij}=\mathrm{e}^{-\phi_{ij}}$.
The two-loop tripole
term~\cite{Ferroglia:2009ep,Ferroglia:2009ii} is
\begin{equation}
  F^{(2)} = 16\sum_{\text{cyclic}} \xi_{ij}\,\phi_{ij}\,
     \big(g_{ik} - g_{jk}\big) ,
  \label{eq:F2}
\end{equation}
summed over $(ijk)=(123),(231),(312)$, with
\begin{equation}
  g_{ij} = \tfrac12(1-\xi_{ij})\,\phi_{ij}^2 - \tfrac{\pi^2}{12}\,\xi_{ij}
     + \tfrac12\,\xi_{ij}\, G_{1,0}(x_{ij}^2) .
  \label{eq:g}
\end{equation}
Here and in the ancillary files we use Goncharov
polylogarithms~\cite{Goncharov:1998kja,Goncharov:2010jf},
\begin{equation}
  G_{a_1,\ldots,a_n}(z) = \int_0^z \frac{\mathrm{d}t}{t-a_1}\,
     G_{a_2,\ldots,a_n}(t) ,
  \label{eq:GPL}
\end{equation}
with $G_a(z)=\log(1-z/a)$ for $a\neq0$ and
$G_{0,\ldots,0}(z)=\log^n z/n!$ for $n$ zeros.

\sect{Method.}
In Feynman gauge, gluon and scalar exchange between lines $i$ and $j$ combine
into the numerator
\begin{equation}
  U_i\cdot U_j \equiv v_i\cdot v_j - n_i\cdot n_j = -\,\xi_{ij}\,\sinh\phi_{ij} ,
  \label{eq:num}
\end{equation}
where $U_i=(v_i,n_i)$ is a ten-dimensional vector. It is null,
$U_i\cdot U_i=0$, so exchanges with both ends on the same line cancel. Each
exchange between two different lines gives one factor $\xi_{ij}$; the web of
Fig.~\ref{fig:webs}(a), for example, is $\xi_{12}\xi_{13}\xi_{23}$ times a
purely gluonic integral. Webs with internal vertices also depend
polynomially on the $n_i\cdot n_j$. Hence every function in
Eq.~\eqref{eq:colour} is a polynomial in the $\xi_{ij}$, as for the
cusp~\cite{Henn:2013wfa,Henn:2012qz},
\begin{equation}
  K_i = \sum_{1\le r+s+t\le3} \xi_{12}^r\,\xi_{13}^s\,\xi_{23}^t\,
  K_{i;rst}(\phi_{12},\phi_{13},\phi_{23}) ,
  \label{eq:xiexp}
\end{equation}
and likewise for $F$ and $h$; there is no term of degree zero.

The terms of degree three come only from webs with three exchanges between
lines, such as Fig.~\ref{fig:webs}(a); up to the factors $\xi_{ij}$ these are the multiple-gluon-exchange and boomerang webs of
Refs.~\cite{Gardi:2013saa,Falcioni:2014pka,Gardi:2021gzz}, and their
coefficients are products of functions of one angle. So are the tripole $F$
and the two-line function $h$, which are also new at three loops. The most
interesting new information is in the coefficients of degree one and two in
the $K_i$, which receive contributions from webs with internal vertices,
Figs.~\ref{fig:webs}(b)--\ref{fig:webs}(d), and are genuine functions of
all three angles.

We regulate the infrared by an exponential damping on line~3
only~\cite{Henn:2023pqn}; webs without an attachment to that line are
scaleless and vanish in dimensional regularization. We obtain $\Gamma^{(3)}$ from the $1/\epsilon$ poles of the
three-loop webs in $D=4-2\epsilon$ and from commutators of one- and two-loop
webs, needed through order $\epsilon^1$ and $\epsilon^0$, respectively,
with color
factors from web
exponentiation~\cite{Gatheral:1983cz,Frenkel:1984pz,Gardi:2010rn,Mitov:2010rp,Gardi:2013ita}.
The webs map onto 13
graph topologies and, with the assignments of their endpoints to the lines,
202 integral families with 3923 master integrals, up to 142 per family for
the H-shaped web. We reduce the integrals by integration by
parts~\cite{Chetyrkin:1981qh,Laporta:2000dsw} with
Kira~\cite{Klappert:2020nbg,Lange:2025fba} and
FireFly~\cite{Klappert:2019emp}, and derive differential equations in the
three angles~\cite{Kotikov:1991pm,Henn:2013pwa}.

We solve them numerically with UNICA~\cite{debb:toappear}, which, unlike the
auxiliary-mass method~\cite{Liu:2017jxz,Liu:2022chg}, works directly in the
physical variables. It solves the differential equations at fixed numerical
$\epsilon$ by matched series expansions around their singular points. The
integrals are regular at singular points inside the Euclidean region, so
local exponents that signal a singularity must be absent
there~\cite{Henn:2013tua,Henn:2013nsa}; this fixes most boundary constants; the rest follow from known
simple integrals~\cite{Grozin:2000cm}. From about fifty digits at
28 to 36 values of $\epsilon$, a rational fit gives the coefficients of
$\Gamma^{(3)}$ to 25--29 digits. We reproduce the two-loop tripole term and the
three-loop diagram of Ref.~\cite{Henn:2023pqn}.

\sect{Cancellation of K3 leading singularities.}
Not all webs have the leading singularities of polylogarithms. Consider the
H-shaped web, Fig.~\ref{fig:webs}(c), and the web with a four-point vertex,
Fig.~\ref{fig:webs}(d), each with two legs on line~1. We use the momentum-space Feynman rules for the lines of
Ref.~\cite{Henn:2023pqn}; the H-shaped web then has five gluon and four
eikonal propagators.
Each web contributes to $\Gamma$ through its
$1/\epsilon$ pole, from the integration over the overall scale. For the
H-shaped web we take the maximal cut in momentum space, for the other web the
residues of its integrand in position space. In both cases this leaves, in
suitable variables $c_2,c_3$, the two-form
\begin{equation}
  \begin{split}
  \omega &= \frac{\mathrm{d}c_2\,\mathrm{d}c_3}
     {\sqrt{(1-c_2^2)(1-c_3^2)\,P}} ,\\
  P &= (1-y_{13}^2)(c_2-y_{12})^2+(1-y_{12}^2)(c_3-y_{13})^2\\
    &\quad -2(y_{23}-y_{12}y_{13})(c_2-y_{12})(c_3-y_{13}) ,
  \end{split}
  \label{eq:omega}
\end{equation}
where $y_{ij}=v_i\cdot v_j$. Since $P$ factors into two linear terms, the
square root vanishes on six lines in the $(c_2,c_3)$ plane. Such a two-form
belongs to a K3 surface~\cite{Brown:2010bw,Bourjaily:2018yfy}, the
two-dimensional analog of an elliptic curve, and integrals with this leading
singularity are not polylogarithms in general.

In the sum of the two webs this leading singularity cancels. In the
H-shaped web it comes from the part of the numerator proportional to the
square of the momentum between the two vertices. This part cancels the
propagator between them and acts as a contact term $V_{\rm pinch}$, which
combines with the four-point vertex $V_4$ into
\begin{equation}
  V_4+V_{\rm pinch}=-g^2\,(U_1\cdot U_1)(U_2\cdot U_3)\,(C_t+C_u) ,
  \label{eq:V4pinch}
\end{equation}
with $C_t=f_{abe}f_{cde}$ and $C_u=f_{ade}f_{cbe}$ ($a,c$ on line~1).
All other terms with this leading singularity are also proportional to
$U_1\cdot U_1$, which vanishes. The K3 leading singularity therefore cancels
for all $n_i$, and likewise for two legs on line~2 or~3. After the
cancellation, the maximal cut of the sum of the two webs is a
$\mathrm{d}\log$ form, as we verified at two kinematic points; we have not
established this for the full off-shell integrand. For ordinary Wilson
lines, $U_i\cdot U_i=1$, the K3 leading singularity remains, so that a larger
function space is likely needed.

\sect{Bootstrap.}
We determine the coefficient functions from the numerical values, in the
spirit of Refs.~\cite{Dixon:2011pw,Caron-Huot:2016owq,Barrera:2025uin}.
Apart from the factors $\xi_{ij}$, we expect the integrals to have constant
leading singularities~\cite{Arkani-Hamed:2010pyv,Henn:2020lye}. Besides the
cancellation above, we checked that for the exchange webs and for the webs
with a three-gluon vertex attached to three different lines the
four-dimensional integrand is a $\mathrm{d}\log$ form. We therefore assume
that the coefficient functions in Eq.~\eqref{eq:xiexp} are pure functions.

We take the letters to be
\begin{equation}
  x_{ij} , \quad 1\pm x_{ij} , \quad
  1 + x_{12}x_{13}x_{23} , \quad x_{ij} + x_{ik}x_{jk} .
  \label{eq:alphabet}
\end{equation}
Up to powers of the $x_{ij}$ these are $\mathrm{e}^{\phi_{ij}}$,
$2\sinh(\phi_{ij}/2)$, $2\cosh(\phi_{ij}/2)$ and
$2\cosh\big((\phi_{12}\pm\phi_{13}\pm\phi_{23})/2\big)$; the product of the
last four is $-4\det(v_i\cdot v_j)$. They are the letters of the two-loop
three-line webs~\cite{Henn:2023pqn}, and a Landau
analysis~\cite{Landau:1959fi,Mizera:2021icv,Hannesdottir:2024hke} of the
position-space integral of the web with a four-point vertex gives exactly
these singular points. The differential equations have further singular
points, most of them apparent. The others, at the zeros of
$x_{12}x_{13}(1+x_{23}^2)+x_{23}(1+x_{13}^2)$ and permutations, where the
projection of one velocity onto the plane of the other two becomes
lightlike, must cancel in the sum over webs. Our
ansatz consists of the iterated integrals
$\int\mathrm{d}\log\alpha_{a_1}\circ\cdots\circ\mathrm{d}\log\alpha_{a_5}$ of
weight five over these letters, with first entries $x_{ij}$ as for the
cusp~\cite{Correa:2012nk}, integrable combinations only, plus, beyond the symbol, iterated
integrals of lower weight multiplied by $\zeta$ values.

With these first entries, the integrable iterated integrals of weight five
are 1729 linearly independent functions, which we count by their
symbols~\cite{Goncharov:2010jf,Duhr:2011zq}. We fit
the coefficients of the monomials in $K_1+K_2+K_3$. In the largest case, the
coefficient of $\xi_{12}^2$, the symmetries leave 179 functions of weight
five and, with the terms of lower weight, 211 unknowns. At each of 15 points
we use the value and its derivatives up to third order along six
directions. The coefficients are integers, which we find by lattice
reduction~\cite{Lenstra:1982eee}. The coefficients of $\xi_{12}$ (183
unknowns) and of $\xi_{13}\xi_{23}$ (136 unknowns) follow in the same way. At 33 points not used in any fit, with $x_{ij}$
between 0.01 and 0.99, the three functions
agree with the data to relative deviations below $7\times10^{-21}$, within
the errors. The individual $K_i$ then follow from one-angle fits, without a
further fit in three variables.

\sect{Result.}
All coefficient functions are pure functions of uniform weight five. Their
symbols have integer coefficients, and
$1-x_{ij}$ and $1+x_{ij}$ occur only in the product $1-x_{ij}^2$, so that
ten letters suffice. The two-line function, for example, is
\begin{equation}
  \begin{split}
  h(\phi) ={}& \tfrac85\,\xi\, \phi(\phi^2+\pi^2)(7\phi^2+3\pi^2)\\
  &+ \tfrac{32}{3}\,\xi^3 \phi^3(\phi^2+\pi^2)\\
  &- 48\, \xi^2\big[G_{0,1,0,0,0}(x^2) + 2G_{1,0,0,0,0}(x^2)\\
  &\quad + \tfrac23\pi^2 G_{1,0,0}(x^2) + \tfrac25\phi^5
     + \tfrac49\pi^2\phi^3\\
  &\quad + \tfrac{1}{45}\pi^4\phi + \tfrac23\pi^2\zeta_3 - 2\zeta_5\big] .
  \end{split}
  \label{eq:h2}
\end{equation}

The functions of three angles appear in the coefficients of degree one and
two of the $K_i$. Since $K_1$ is symmetric under the exchange of lines~2
and~3, and $K_2$ and $K_3$ follow from $K_1$ by relabeling, all are determined
by $K_{1;200}$, $K_{1;110}$, $K_{1;101}$, $K_{1;100}$ and $K_{1;001}$. Up to
products of functions of one angle, the coefficients of degree two are
classical polylogarithms $\mathrm{Li}_k$, $k\le5$, of
$-x_{12}\,x_{13}^{\pm1}x_{23}^{\pm1}$ and $x_{ij}^2$, multiplied by
polynomials in the angles. The coefficients of degree one contain in
addition polylogarithms of depth two. They are not independent: we find
\begin{equation}
  \begin{split}
  K_{1;001} ={}& \tfrac13\big(K_{2;001}+K_{3;001}\big)\\
  &- \tfrac83\,\phi_{23}\big[5(\phi_{12}^2-\phi_{13}^2)^2\\
  &+ 2(\phi_{12}^2+\phi_{13}^2)(\phi_{23}^2+\pi^2)\big] ,
  \end{split}
  \label{eq:K001}
\end{equation}
so that $K_{1;001}$, which is not related to $K_{2;001}$ and $K_{3;001}$ by a
relabeling of the lines, is fixed by them up to a polynomial.
The ancillary files give all coefficient functions as Goncharov
polylogarithms of the $x_{ij}$, their symbols, and numerical values at
benchmark points.

On color-singlet states of three lines, $\T_{(123)}$ vanishes and the three
$\Q_{(ij;ik)}$ and the $-\X_{(ij)}$ act as one operator, so that the
three-line part of $\Gamma^{(3)}$ is that operator times
\begin{equation}
  H = K_1+K_2+K_3-\sum_{i<j} h(\phi_{ij}) .
  \label{eq:H}
\end{equation}
In $H$ the products of polylogarithms in the cubic terms of the individual
$K_i$ cancel, and the part of $H$ cubic in the $\xi_{ij}$ is the polynomial
\begin{equation}
  \begin{split}
  H\big|_{\xi^3} = -\frac{32}{3}\sum_{a}{}&\xi_a\phi_a(\phi_a^2+\pi^2)\\
     &\times(\xi_a\phi_a-\xi_b\phi_b)(\xi_a\phi_a-\xi_c\phi_c) .
  \end{split}
  \label{eq:Hcubic}
\end{equation}
Here $a$ runs over the three pairs of lines, $a=12,13,23$, and $b,c$ are the
other two pairs. The sum vanishes when
$\xi_{12}\phi_{12}=\xi_{13}\phi_{13}=\xi_{23}\phi_{23}$, in particular for
equal cusp angles and equal $n_i\cdot n_j$. In this symmetric configuration
$H$ is therefore at most quadratic in the common scalar product $n_i\cdot
n_j$.

\sect{Limits and checks.}
None of the following limits was used as input to the bootstrap of the
three-angle functions. When lines $j$ and $k$ coincide ($v_j=v_k$,
$n_j=n_k$), they act as one line, which by Eq.~\eqref{eq:QX} requires
$F\to0$, $K_j,K_k\to0$ and $K_i\to2h(\phi_{ij})$. The first three limits
hold; the last determines $h$, which we confirmed by a direct evaluation of
two-line webs in position space.

When all three lines become lightlike, $\phi_{ij}\to\infty$ with
$\phi_{ij}-\phi_{ik}-\phi_{jk}\to-\infty$ for each pair, as for vanishing
masses at fixed momenta, the massless
result~\cite{Mitov:2006xs,Becher:2007cu,Almelid:2015jia} requires $F\to0$
and $H\to96\,(\zeta_5+2\zeta_2\zeta_3)$, which our result reproduces.

When lines~1 and~2 become lightlike and line~3 stays massive,
$\phi_{13},\phi_{23}\to\infty$ with
$\rho=\mathrm{e}^{\phi_{12}-\phi_{13}-\phi_{23}}$ fixed, all $\xi_{ij}\to1$
and $H$ depends on $\rho$ alone; it is real for $\rho>0$. In the physical
region of Refs.~\cite{Liu:2022elt,Gardi:2025lws}, $\rho=-r$ with $0<r<1$,
approached as $r+\mathrm{i}0$, we find
\begin{equation}
  \tfrac12\,\mathrm{Re}\,H = F^{(3)}_{h2}(r)\big|_{\text{weight 5}} ,
  \label{eq:onemass}
\end{equation}
the terms of weight five of the function $F^{(3)}_{h2}$ of
Refs.~\cite{Liu:2022elt,Gardi:2025lws}. Its terms of lower weight are expected from
exchanges with both ends on the massive line, which cancel for
Maldacena--Wilson lines. The ancillary files give both the
real and the imaginary part of $H$ as polylogarithms.

When line~1 becomes lightlike, $\phi_{12},\phi_{13}\to\infty$ with
$\delta=\phi_{12}-\phi_{13}$ fixed, the powers of $\phi_{12}+\phi_{13}$
that grow in the individual $K_i$ and $h(\phi_{ij})$ cancel, and $H$ has a
finite limit. With $y=x_{23}$ and $z=\mathrm{e}^{-\delta}$, its symbol has
the five letters
\begin{equation}
  \{\,y,\ z,\ 1-y^2,\ y+z,\ 1+yz\,\},
  \label{eq:lightlike}
\end{equation}
and its first two entries are $y$ or $z$; the ancillary files give $H$
in this limit. As shown at two loops in Ref.~\cite{Gardi:2025ule}, whose
result we reproduce with $F^{(2)}$ and $\xi_{ij}\to\coth\phi_{ij}$, the
limit gives the soft anomalous dimension with a massless line. Hence $H$ is the
three-line part of the three-loop soft anomalous dimension for two massive
Maldacena--Wilson lines and one massless line, which was not known before.

Finally, we evaluated the $K_i$ independently in position space, without
integration by parts or differential equations. A code for four lines with
two of them merged agrees with all three $K_i$, monomial by monomial, to
$5\times10^{-8}$ at two kinematic points.

\sect{Discussion.}
Does supersymmetry restrict the geometries that appear in the soft
anomalous dimension? Here the K3 leading singularities of individual webs
cancel by the same property, $U_i\cdot U_i=0$, that removes exchanges with
both ends on one line. It would be interesting to know whether this persists
at higher loops and for more lines, where Calabi--Yau geometries of higher
dimension can appear in individual integrals~\cite{Bourjaily:2018yfy}.

This first three-loop soft anomalous dimension of three massive lines is
a step toward QCD, where exchanges with both ends on one line no longer cancel, functions
of lower weight appear, as for one massive line~\cite{Liu:2022elt}, and the
cancellation of the K3 leading singularity described above no longer
applies. For the cusp of ordinary Wilson
lines, the matter content enters only through an effective
coupling~\cite{Grozin:2014hna,Grozin:2015kna}. We find the same for the
fermion loops in the three-loop tripole term and expect it to hold for three
lines in general.
 Our numerical method applies to QCD
without change: UNICA already evaluates the integrals needed there.

It would be interesting to test on our functions the constraints derived
very recently for four lines~\cite{Gardi:2026zxs,He:2026syr}.

\begin{acknowledgments}
\sect{Acknowledgments.}
Claude Opus~5.5, Claude Fable~5.2 (Anthropic) and Codex with GPT-6
(OpenAI) were used to write and run code, carry out checks and help edit the
manuscript; the author takes full responsibility for all results.
Funded by the European Union (ERC, UNIVERSE PLUS, 101118787). Views and
opinions expressed are, however, those of the author only and do not
necessarily reflect those of the European Union or the European Research
Council Executive Agency. Neither the European Union nor the granting
authority can be held responsible for them.
\end{acknowledgments}

\bibliography{refs}

\end{document}